\documentclass[preprint,12pt,a4paper]{elsarticle}

\usepackage[a4paper,margin=2.5cm]{geometry} 
\usepackage[T1]{fontenc}
\usepackage[utf8]{inputenc}
\usepackage{mathptmx}
\usepackage{amsmath,amssymb}
\usepackage{graphicx}
\usepackage{booktabs,longtable,array}
\usepackage[table]{xcolor}
\usepackage{soul}
\usepackage[version=4]{mhchem}
\usepackage{pifont}
\usepackage{textcomp}
\usepackage[font=footnotesize,labelfont=bf,labelsep=period]{caption}
\usepackage{microtype}
\usepackage{flafter} 
\usepackage[colorlinks=true,linkcolor=blue!50!black,citecolor=blue!50!black,urlcolor=blue!50!black]{hyperref}
\biboptions{sort&compress}

\newif\ifshownotes \shownotesfalse
\definecolor{hlY}{HTML}{FFFF00}
\definecolor{hlR}{HTML}{EA9999}
\definecolor{hlP}{HTML}{F4CCCC}
\definecolor{hlL}{HTML}{FFF2CC}
\soulregister\cite7
\soulregister\citep7
\soulregister\ref7
\soulregister\eqref7
\soulregister\ce7

\newif\ifshowchanges \showchangesfalse
\definecolor{hlC}{HTML}{CFE2F3}
\newcommand{\chg}[1]{\ifshowchanges{\sethlcolor{hlC}\hl{#1}}\else#1\fi}
\newif\ifshowrev \showrevfalse
\definecolor{hlV}{HTML}{D9EAD3}
\newcommand{\rev}[1]{\ifshowrev{\sethlcolor{hlV}\hl{#1}}\else#1\fi}
\newif\ifshowpend \showpendfalse
\definecolor{hlO}{HTML}{FCE5CD}
\definecolor{pendc}{HTML}{B45309}

\newcommand{\cmark}{\ding{51}}
\newcommand{\xmark}{\ding{55}}
\newcommand{\pmV}{pm\,V$^{-1}$}

\graphicspath{{figures/}}
\makeatletter
\def\ps@pprintTitle{\let\@oddhead\@empty\let\@evenhead\@empty\let\@oddfoot\@empty\let\@evenfoot\@oddfoot}
\makeatother

\begin{document}

\begin{frontmatter}

\title{Discovery of Novel Second-Order Nonlinear Optical Materials via Ensemble Graph Neural Networks and First-Principles Calculations}

\author[a]{Yomn Alkabakibi\corref{cor1}}
\ead{Yomn.Alkabakibi@Skoltech.ru}
\author[b]{Abudukadi Tudi}
\author[a]{Artem R. Oganov}

\cortext[cor1]{Corresponding author.}

\address[a]{Skolkovo Institute of Science and Technology, Bolshoy Boulevard 30, bld. 1, Moscow 121205, Russia}
\address[b]{Research Center for Crystal Materials, CAS Key Laboratory of Functional Materials and Devices for Special Environmental Conditions, Xinjiang Key Laboratory of Functional Crystal Materials, Xinjiang Technical Institute of Physics and Chemistry, CAS, 40-1 South Beijing Road, Urumqi 830011, China}

\begin{abstract}
Functional second-order nonlinear optical (NLO) crystals require a delicate balance of multiple, often competing properties. While a large second-harmonic generation (SHG) coefficient and a wide band gap are fundamental requirements, practical NLO performance also depends critically on refractive index, birefringence and phase-matchability, as well as thermal stability. Achieving an optimal combination of these interdependent properties remains a significant challenge, further compounded by the computational cost of evaluating them from first principles. In this work, an eleven-member ensemble of Atomistic Line Graph Neural Network (ALIGNN) models, trained to predict the Kurtz--Perry (KP) coefficient, is used to screen the Alexandria database, and every prediction carries a confidence measure from the spread of the ensemble. The 67,619 stable non-centrosymmetric structures were divided into non-cubic and cubic subsets, and three ranks of Pareto fronts of predicted coefficient against band gap were built over the full and the high-confidence set of each. Crystal structures that overlap between the ensemble's training set and the fronts are reproduced to the ensemble's reported accuracy. Experimentally measured NLO crystals recovered by the fronts, including {\ce{CdGeAs2}}, {\ce{LiB3O5}} and {\ce{Ga4PbS7}}, are predicted close to their measured coefficients, and for materials whose SHG response had been computed before, such as {\ce{LiHgPS4}}, {\ce{Mg(AlTe2)2}} and the nitride {\ce{NaNbN2}}, the calculations add the HSE06 band gaps and birefringences that decide their usefulness. First-principles calculations confirm 23 front members never studied for SHG as promising infrared and ultraviolet NLO materials, among them the nitride {\ce{Na2HfWN4}} (HSE06 gap 3.79~eV, 0.76\,$\times$\,{\ce{AgGaS2}}), {\ce{Be(GaS2)2}} (3.00~eV, 1.17\,$\times$\,{\ce{AgGaS2}}), the tellurides {\ce{In2HgTe4}} and {\ce{Cd(Ga3Te5)2}} (1.39 and 1.31~eV, 11.9 and 8.6\,$\times$\,{\ce{AgGaS2}}) and the oxyfluoride {\ce{Na3NbOF6}} (6.07~eV, 1.2\,$\times$\,KDP).
\end{abstract}

\begin{keyword}
nonlinear optical materials \sep second-harmonic generation \sep graph neural networks \sep high-throughput screening \sep Pareto optimization \sep Alexandria database \sep first-principles validation
\end{keyword}

\end{frontmatter}

\section{Introduction}\label{sec:intro}

Second-order nonlinear optical (NLO) crystals underpin a broad range of modern photonic technologies, from solid-state laser frequency conversion and optical parametric oscillation to electro-optic modulation and the generation of coherent light in spectral regions inaccessible to conventional laser gain media~\cite{Boyd2020,Sirleto2023}. An optical material is, in the broadest sense, any medium whose function is to control electromagnetic radiation in the ultraviolet, visible, or infrared; an NLO material is more specifically a crystal that responds anisotropically and nonlinearly to an intense optical field, generating frequency-converted output such as the second harmonic of the incident beam~\cite{Boyd2020}. The continued advance of laser science creates a persistent demand for new NLO crystals that combine a strong nonlinear response with the auxiliary properties required for practical device operation.

Identifying a functional second-order NLO crystal is, however, a multi-constraint problem. The first constraint is symmetry. By Neumann's principle, every macroscopic property tensor must be invariant under the symmetry operations of the crystal's point group; the third-rank tensor $\chi^{(2)}$ changes sign under inversion and therefore vanishes in centrosymmetric crystals, restricting second-order responses to non-centrosymmetric (NCS) crystals~\cite{Boyd2020,Nye1985}. The second constraint is phase matching. The fundamental and second-harmonic waves must remain in phase along the interaction length, the distance within the crystal over which they propagate together and exchange energy; otherwise, the dispersion of the refractive index causes harmonic light generated at different depths to interfere destructively. In birefringent crystals, the birefringence can be used to compensate this dispersion for a suitable propagation direction and polarization~\cite{Boyd2020,Halasyamani1998}. Consequently, an NCS crystal with a large $\chi^{(2)}$ but insufficient birefringence may remain useful in quasi-phase-matched geometries, but it is not a conventional phase-matchable NLO crystal.

The refractive-index dispersion that governs phase matching is itself linked, through the Kramers--Kronig relations, to the electronic absorption edge and hence to the band gap: a wider gap pushes the absorption edge to higher energy and flattens the dispersion curve~\cite{Boyd2020}. A wide band gap is doubly desirable, because it also raises the laser-induced damage threshold by suppressing the multi-photon absorption that would otherwise drive thermal or dielectric breakdown of the crystal~\cite{Jackson1997,Kang2022}. Yet the same electronic rigidity that produces a wide gap binds the valence electrons more tightly and makes them harder to polarize, so that wide-gap crystals tend to display small second-order susceptibilities, whereas narrow-gap crystals respond strongly and exhibit large $\chi^{(2)}$. This inverse correlation between band gap and second-order coefficient is well established across inorganic NCS crystals, both empirically~\cite{Jackson1997} and in high-throughput calculations~\cite{Nyiri2026}, and is underpinned analytically by two results. Miller's rule~\cite{Miller1964},
\begin{equation}
\displaystyle
\chi^{(2)}_{ijk}(-2\omega;\omega,\omega)
  = \Delta_{ijk}\,\chi^{(1)}_{ii}(2\omega)\,\chi^{(1)}_{jj}(\omega)\,\chi^{(1)}_{kk}(\omega),
\label{eq:miller}
\end{equation}
places essentially all material dependence in $\chi^{(1)}$ through the near-material-independent $\Delta_{ijk}$. Combined with the decay of $\chi^{(1)}$ with increasing gap---$E_g^{-1/2}$ under Moss's rule, $E_g^{-2}$ for a single Sellmeier/Penn oscillator---the cubic dependence in Eq.~\eqref{eq:miller} yields exponents between $E_g^{-3/2}$ and $E_g^{-6}$~\cite{Phillips1969,Levine1973,Moss1985}. More recently, sum-rule arguments applied within a two-band model have been shown to bound the static response as~\cite{Taghizadeh2021}
\begin{equation}
\displaystyle
\bigl|\chi^{(2)}_{iii}(0)\bigr| \;\leq\; \frac{24\,e^{3}E_{0}^{2}\,\Xi}{\varepsilon_{0}}\,E_{g}^{-4},
\label{eq:bound}
\end{equation}
with $E_{0}$ the electron hopping amplitude, $\varepsilon_{0}$ the vacuum permittivity and $\Xi$ a dimensionless geometric factor fixed by the lattice and hopping range~\cite{TanRappe2019}; for $\Xi=1$ and $E_{0}=0.2$~eV this gives $|\chi^{(2)}| \lesssim 1.74\times10^{4}\,E_{g}^{-4}$~pm\,V$^{-1}$ ($E_{g}$ in eV). Both routes therefore predict a steep monotonic decay of the attainable second-order response as the gap widens.

Designing an NLO crystal is therefore an exercise in compromise: the second-order susceptibility must be traded off against the band gap and the birefringence, subject to the further constraints that its composition and stoichiometry be chemically reasonable and synthetically accessible~\cite{Halasyamani1998,Kang2022}. There is no single optimum; rather, the materials of interest constitute a Pareto front of mutually non-dominated compromises that span the infrared (narrow gap, very large $\chi^{(2)}$) to the deep ultraviolet (wide gap, modest $\chi^{(2)}$).

Exploring this trade-off across the vast space of conceivable crystals by first-principles methods is prohibitively expensive. Density functional theory and density-functional perturbation theory can compute SHG tensors to good accuracy~\cite{Rashkeev1998,Aversa1995}, but the cost of evaluating the full set of properties for every candidate makes exhaustive screening of large databases impractical. Over the past several years, machine-learning (ML) surrogates have emerged as a powerful alternative, learning structure--property relationships directly from data and delivering property predictions orders of magnitude faster than first-principles calculations~\cite{Xie2023,An2025,Trinquet2024,Trinquet2025}. The reliability of such surrogates, however, depends strongly on the training data, the choice of target, the data preprocessing and---critically for deployment---on the ability to quantify the confidence of each individual prediction.

In our previous work~\cite{Alkabakibi2025}\chg{, the prediction step was addressed} by training an ensemble of Atomistic Line Graph Neural Network (ALIGNN) models~\cite{Choudhary2021} on the Novel Opto-electronic Materials Discovery (NOEMD) database~\cite{Xie2023}, using the Kurtz--Perry (KP) coefficient~\cite{Kurtz1968} as a single scalar descriptor of the SHG response; the ensemble reproduced the KP coefficient with 82.5\% of test predictions meeting a combined absolute/relative error criterion (Eq.~\ref{eq:criterion} below). Here we take the necessary step of deploying that ensemble at scale. We screen the Alexandria database~\cite{Schmidt2023,Schmidt2021}---one of the largest available collections of DFT-relaxed crystal structures---with the eleven most reliable models of that ensemble, filter it to stable, non-centrosymmetric candidates, and divide the survivors into non-cubic and cubic subsets. Every prediction of the ensemble carries its own confidence measure, the ensemble spread. We construct Pareto fronts of ranks 1 to 3 of predicted KP coefficient against band gap over both the full set and its high-confidence part. We then report the most interesting findings along all three layers of fronts: front members that occur in the training database, which test the reproducibility of the models; established NLO crystals with a measured response; materials whose response has been investigated computationally before; and novel materials, never studied for their second-order response, that the ensemble brought to the surface and whose promise first-principles calculations confirm.

\section{Methods}\label{sec:methods}

\subsection{The Kurtz--Perry coefficient and the ALIGNN ensemble}\label{sec:kp}

We represent the SHG response of each crystal by the Kurtz--Perry (KP) coefficient, $d_\mathrm{KP}$, a single rotationally invariant scalar derived from the full second-order susceptibility tensor that was originally introduced to interpret powder SHG measurements~\cite{Kurtz1968}. Condensing the tensor into one scalar makes the target tractable for ML while preserving the magnitude of the nonlinear response. Our predictive model is an ensemble of ALIGNN graph neural networks~\cite{Choudhary2021}, which encode both the two-body (atom--bond) and the three-body (bond--angle) interactions of a crystal structure. The models were trained on the NOEMD database~\cite{Xie2023}, comprising 2,274 non-centrosymmetric nonlinear crystals---each represented as a pymatgen structure~\cite{Ong2013} with its first-principles SHG tensor, and many generated by chemically informed composition enumeration~\cite{Davies2016}---using $\ln(d_\mathrm{KP})$ as the regression target to accommodate the several-orders-of-magnitude range of the coefficient. As detailed in \chg{the previous study}~\cite{Alkabakibi2025}, thirty models were produced by repeated shuffle-split cross-validation; for the present screening we retained the eleven best-performing models to constitute the deployment ensemble. For every input structure each model returns a KP prediction, and we summarize the ensemble by its mean, $\mu$, and standard deviation, $\sigma$.

Explicitly, in Voigt notation and with Kleinman symmetry assumed, the KP coefficient is the rotational invariant~\cite{Kurtz1968,Trinquet2024}
\begin{equation}
\begin{aligned}
d_\mathrm{KP}^{2} ={}& \tfrac{5}{7}\,d_{14}^{2} + \tfrac{19}{105}\left(d_{11}^{2}+d_{22}^{2}+d_{33}^{2}\right)\\
&+ \tfrac{13}{105}\left(d_{11}d_{12}+d_{11}d_{13}+d_{22}d_{21}+d_{22}d_{23}+d_{33}d_{31}+d_{33}d_{32}\right)\\
&+ \tfrac{44}{105}\left(d_{15}^{2}+d_{16}^{2}+d_{24}^{2}+d_{26}^{2}+d_{35}^{2}+d_{34}^{2}\right) + \tfrac{13}{105}\left(d_{16}d_{23}+d_{24}d_{31}+d_{35}d_{12}\right)
\end{aligned}
\label{eq:kp}
\end{equation}
Being a rotational invariant, $d_\mathrm{KP}$ does not depend on the orientation of the crystallographic frame, and it collapses to $d_\mathrm{KP}=(5/7)^{1/2}\,d$ for classes $\bar{4}3m$ and $\bar{4}2m$, in which Kleinman symmetry leaves one independent component.

\subsection{The Alexandria database and filtration}\label{sec:alexandria}

As the screening pool we adopted the Alexandria database~\cite{Schmidt2023,Schmidt2021}, a large repository of inorganic crystal structures relaxed within density-functional theory (DFT) using the Perdew--Burke--Ernzerhof (PBE) generalized-gradient approximation to the exchange--correlation functional, together with the electronic and thermodynamic properties computed at that level. Two filters were applied. First, all centrosymmetric structures were removed, because the second-order susceptibility vanishes identically in the presence of an inversion center~\cite{Boyd2020,Nye1985}; only the 138 non-centrosymmetric space groups were retained. Second, thermodynamic stability was enforced by discarding every structure lying more than 10~meV\,atom$^{-1}$ above the convex hull of formation energies, a conventional threshold for (meta)stability and synthesizability~\cite{Sun2016}. We deliberately did not exclude structures with a reported zero band gap: because the PBE functional systematically underestimates band gaps, an aggressive gap cut would risk discarding genuinely small- but finite-gap materials whose strong nonlinear response is precisely of the kind sought at the infrared end of the trade-off. Applying these filters to Alexandria left 67,619 eligible structures, which constitute the screening set analyzed below.

\subsection{Ensemble screening and confidence metric}\label{sec:screening}

Each structure in the screening set was evaluated by all eleven ensemble members, yielding a mean predicted KP coefficient $\mu$ and an ensemble standard deviation $\sigma$ per structure. Because the absolute spread of predictions naturally grows with the magnitude of the response, we quantified predictive confidence by the relative standard deviation, $\sigma/\mu$, rather than by $\sigma$ alone. A prediction was classed as high-confidence when $\sigma/\mu<0.25$, that is, when the eleven models agree to within a quarter of their mean, and as low-confidence otherwise. Of all 67,619 screened structures, 8,335 (12.3\%) were predicted with high confidence. This per-structure confidence measure is essential when a model is extrapolated beyond its training distribution, as it flags low-confidence predictions, for which the models disagree and which should therefore be treated with caution.

Predictive accuracy is assessed with the criterion established in \chg{previous work}~\cite{Alkabakibi2025}. With $\delta_\mathrm{abs}=|d_\mathrm{KP}^\mathrm{ref}-d_\mathrm{KP}^\mathrm{pred}|$ and $\delta_\mathrm{rel}=\delta_\mathrm{abs}/d_\mathrm{KP}^\mathrm{ref}$, where $d_\mathrm{KP}^\mathrm{ref}$ is the measured or computed reference value, a prediction is counted as reliable when
\begin{equation}
\delta_\mathrm{abs} < 1~\mathrm{pm\,V^{-1}} \qquad\text{or}\qquad \delta_\mathrm{rel} < 0.5 .
\label{eq:criterion}
\end{equation}
The disjunction is deliberate. A fixed absolute tolerance is meaningless for the strongest crystals and a fixed relative tolerance is meaningless for the weakest, so a prediction is accepted if it satisfies either. Applied to the NOEMD test set this criterion was met by 82.5\% of predictions~\cite{Alkabakibi2025}. Throughout this paper the ensemble spread $\sigma/\mu$ and the accuracy criterion of Eq.~(\ref{eq:criterion}) are kept distinct: the former is a confidence measure available before any reference value exists, the latter an accuracy measure that requires one.

\subsection{Pareto-front construction}\label{sec:pareto}

\rev{Birefringent phase matching is a prerequisite for practical SHG in bulk crystals, and it requires a non-zero birefringence, which vanishes identically by symmetry in optically isotropic cubic crystals, whatever the magnitude of their nonlinear coefficient. Cubic crystals nevertheless remain useful under quasi-phase-matching schemes~\cite{Boyd2020}, so rather than discard them we divided the screening set into a non-cubic subset of 60,556 optically anisotropic structures, of which 7,789 are predicted with high confidence ($\sigma/\mu<0.25$), and a cubic subset (space groups 195--230) of 7,063 structures, of which 546 are predicted with high confidence. To rank candidates we framed the discovery task as the simultaneous maximization of two competing objectives, the predicted KP coefficient and the direct band gap reported by Alexandria, and computed the Pareto front of mutually non-dominated structures~\cite{Gopakumar2018}. A structure lies on the front if no other structure exceeds it in one objective without being inferior in the other. Within each subset two fronts were constructed: one over the full set, which emphasizes discovery by admitting strong but possibly low-confidence predictions, and one over the high-confidence set, which emphasizes reliability. Fronts of higher rank were then obtained by non-dominated sorting: the members of both rank-1 fronts were removed from both sets and the two fronts recomputed to give rank 2, and the procedure was repeated once more to give rank 3. Across the two subsets and three ranks the fronts contain 359 structures, 235 non-cubic and 124 cubic.}

\subsection{First-principles validation}\label{sec:dft}

The validation calculations of this work were performed with the CASTEP plane-wave pseudopotential code~\cite{Clark2005}, except for the hybrid-functional band gaps described below, and are therefore computationally independent (different code and pseudopotentials) of the calculations that underlie the NOEMD training labels, which were obtained with VASP.

The CASTEP calculations used the Perdew--Burke--Ernzerhof (PBE) generalized-gradient functional~\cite{Perdew1996}, norm-conserving pseudopotentials~\cite{Rappe1990,Lin1993,Lee1996}, a plane-wave kinetic-energy cut-off of 750~eV and Monkhorst--Pack Brillouin-zone sampling~\cite{Monkhorst1976} at a spacing of 0.04~{\AA}$^{-1}$. Each Alexandria structure was first re-relaxed with the default ``Fine'' convergence criteria of Materials Studio CASTEP (total-energy change $1\times10^{-5}$~eV\,atom$^{-1}$, maximum force 0.03~eV\,{\AA}$^{-1}$, maximum stress 0.05~GPa and maximum displacement $1\times10^{-3}$~{\AA}), and all subsequent calculations were performed on the relaxed geometries.

Band gaps are reported at two levels of theory. The semilocal PBE gap is quoted because it is directly comparable to the Alexandria band gap used as the screening variable. The screened-hybrid HSE06 gap~\cite{Heyd2003}, with an exact-exchange mixing parameter of 0.25, was computed with the GPU plane-wave code PWmat~\cite{Jia2013} using optimized norm-conserving Vanderbilt pseudopotentials~\cite{Hamann2013}, and is used for every transparency, damage-threshold and two-photon-absorption argument.

The linear optical response was obtained from the imaginary part of the dielectric function, computed from the interband transitions with tetrahedron-method Brillouin-zone integration, and its real part from the Kramers--Kronig transformation. The static second-order susceptibility tensor was computed in the sum-over-states formalism of Lin et al.~\cite{Lin1999,Zhang2015}, in which $\chi^{(2)}$ is partitioned into virtual-electron and virtual-hole contributions. Because semilocal functionals underestimate band gaps, a scissor operator~\cite{Levine1989,Nastos2005} was applied in the second-order calculations, shifting the conduction bands rigidly by the difference between the HSE06 and PBE gaps of each structure (Section~\ref{sec:comp}). Tensors are reported in the standardized conventional Cartesian setting, and Kleinman symmetry was confirmed for every structure.

The refractive indices follow from the same calculations, and the birefringence quoted throughout, $\Delta n=n_\mathrm{max}-n_\mathrm{min}$, is evaluated at 1064~nm.

Each computed tensor was then reduced to the same scalar the models predict, the Kurtz--Perry rotational average of Eq.~(\ref{eq:kp}), so that predictions, calculations and measurements are compared as one quantity. Unless stated otherwise every coefficient in Section~\ref{sec:results} is a $d_\mathrm{KP}$ value in \pmV{}. Two reference points are used throughout. The infrared benchmark \ce{AgGaS2}, for which the point group $\bar{4}2m$ admits a single independent component $d_{36}=13.9$~\pmV{}~\cite{XingChen2025}, corresponds to $d_\mathrm{KP}=11.75$~\pmV{}; and KDP, with $d_{36}=0.39$~\pmV{}~\cite{XingChen2025}, corresponds to $d_\mathrm{KP}=0.33$~\pmV{}. We note that values of 23--24~\pmV{} for $d_{36}$(\ce{AgGaS2}) still circulate, including on commercial datasheets; these derive from pre-1997 parametric-fluorescence measurements, and the dedicated absolute-scale determination of Zondy and co-workers, which spans phase-matched interactions from 10.2 to 0.78~\textmu m, gives $|d_{36}|=13\pm2$~\pmV{}~\cite{Zondy1997}, consistent with the value adopted here.

\section{Data Description}\label{sec:data}

The 67,619 structures that passed filtration are chemically and structurally diverse, providing a stringent test of the ensemble across the breadth of NCS inorganic chemistry. The set is dominated by tetragonal (19.5\%) and orthorhombic (19.5\%) structures, followed by hexagonal (16.0\%), trigonal (15.4\%), monoclinic (12.9\%), cubic (10.4\%), and triclinic (6.3\%) symmetries, with the space groups $P\bar{6}2m$ (189), $F\bar{4}3m$ (216), $R3m$ (160), and $P1$ (1) the most populous. Compositionally the set is oxygen-rich---oxygen appears in roughly one quarter of all structures---and otherwise spans the main-group p-block elements (Ge, P, Si, Al, Ga, In, As), alkali and alkaline-earth metals, a substantial hydride population, and numerous transition-metal and rare-earth compounds. Unit cells range from 2 to 175 atoms (median 12). 33.4\% of the structures are nominally metallic or zero-gap, the median gap is 0.02~eV, and the distribution extends to 8.60~eV. The large zero-gap population underscores the rationale for retaining such structures, since PBE underestimation places many small-gap, NLO-relevant semiconductors in or near this bin. \rev{Optically isotropic cubic crystals make up 10.4\% of the screening set and are treated as a separate subset in the analysis that follows (Section~\ref{sec:pareto}).}

\section{Results and Discussion}\label{sec:results}


\subsection{Pareto fronts with a confidence measure}\label{sec:fronts}

\begin{figure}[tbp]
\centering
\includegraphics[width=\textwidth]{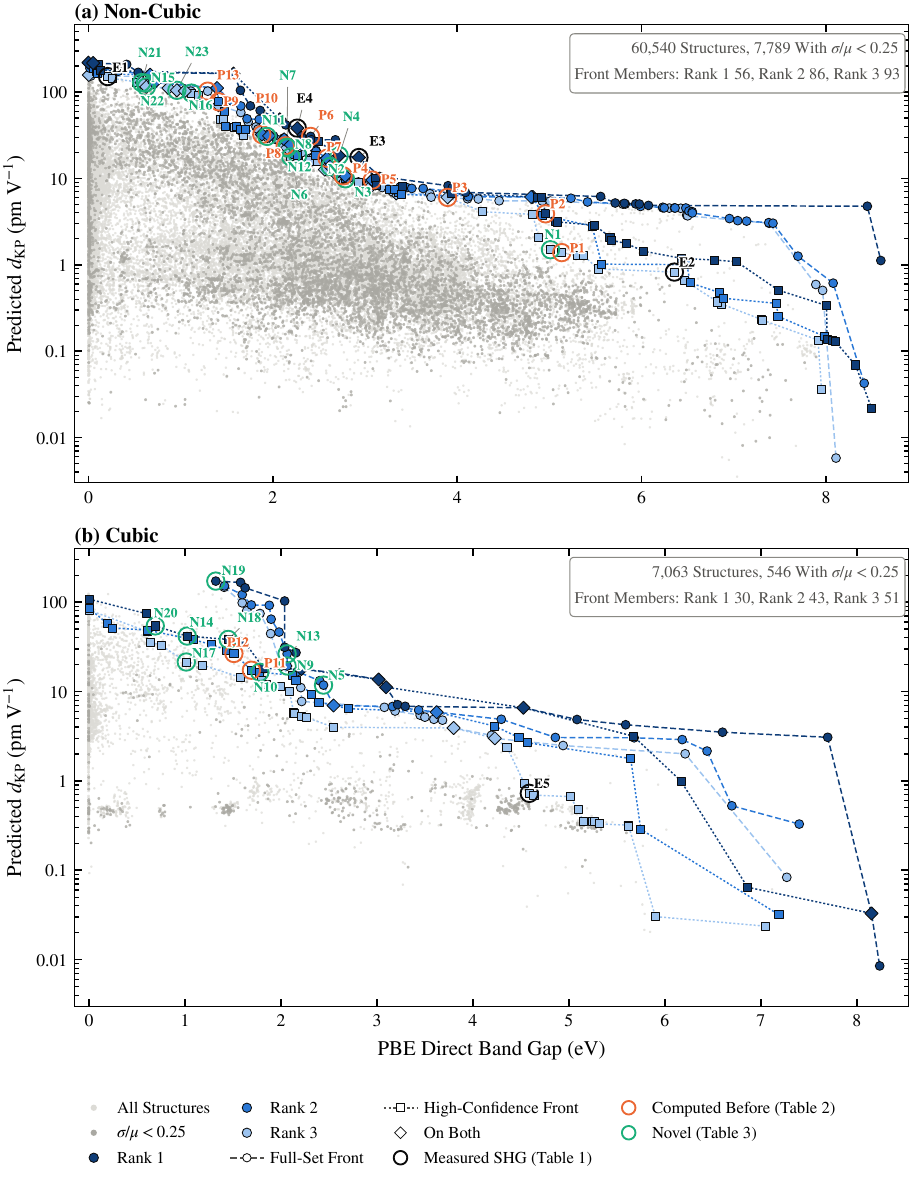}
\caption{Pareto fronts of ranks 1--3 of predicted Kurtz--Perry coefficient against PBE direct band gap for (a) the non-cubic and (b) the cubic subset. Light-grey markers are all structures and darker grey markers the high-confidence predictions ($\sigma/\mu<0.25$). Front members are colored by rank (rank 1 darkest) and shaped by the front on which they lie: full-set front (circles, dashed lines), high-confidence front (squares, dotted lines) or both (diamonds). Rings and labels mark the materials of Tables~\ref{tab:exp}--\ref{tab:novel}: measured SHG (E, black), computed before (P, orange) and novel (N, green).}
\label{fig:fronts}
\end{figure}

Across the screening set the ensemble-averaged KP coefficient spans nearly five orders of magnitude, from ${\approx}0.004$~\pmV{} to ${\approx}219$~\pmV{}.  The fronts trace the trade-off anticipated on physical grounds~\cite{Jackson1997}: they descend from narrow-gap arsenides and tellurides with very large predicted coefficients, through mid-gap chalcogenides and nitrides, to wide-gap borates, sulfates and fluorides (Figure~\ref{fig:fronts}). We report the most interesting findings across all fronts rather than every structure; the complete first-principles results are given in the Supplementary Information. The front members fall into four groups, assigned in this order: members whose composition and space group occur in NOEMD, which test the reproducibility of the models (Section~\ref{sec:noemd}); members with a measured second-order coefficient for the same phase (Section~\ref{sec:exp}); members whose second-order response has been investigated computationally before, in high-throughput density-functional perturbation theory (DFPT)~\cite{Trinquet2025} or in a dedicated study~\cite{Cheng2025} (Section~\ref{sec:comp}); and novel members, for which no second-order response has been reported for the same phase (Section~\ref{sec:novel}).

\subsection{Reproduction of the training labels}\label{sec:noemd}

For all 69 front members of the screening set also present in NOEMD with identical structures, predictions satisfy the criterion of Eq.~(\ref{eq:criterion}), including 42 non-cubic and 27 cubic members, irrespective of confidence. This confirms the ensemble's agreement with its training labels, but does not assess its predictive accuracy on unseen materials, which the following sections address.

\subsection{Experimentally measured NLO crystals}\label{sec:exp}

Five front members that are not in NOEMD have a measured second-order response for the same phase (Table~\ref{tab:exp}); for four of them the prediction meets Eq.~(\ref{eq:criterion}).

\begin{table}[tbp]
\centering
\caption{Front members whose second-order response has been measured. Coefficients are Kurtz--Perry rotational averages in pm\,V$^{-1}$; the measured tensor or powder result is reduced to $d_\mathrm{KP}$ as described in the footnote. The Eq.~(\ref{eq:criterion}) column compares the prediction with the measured value. IDs label the materials in Figure~\ref{fig:fronts}.}\label{tab:exp}
\fontsize{9}{11}\selectfont
\setlength{\tabcolsep}{4.0pt}
\begin{tabular}{@{}l l l c r l r c l@{}}
\toprule
ID & Material & Space group & $\sigma/\mu$ & $d_\mathrm{KP}^\mathrm{ML}$ & Measured & $d_\mathrm{KP}^\mathrm{exp}$ & Eq.~(\ref{eq:criterion}) & Ref. \\
\midrule
E1 & \ce{CdGeAs2} & $I\bar{4}2d$ (122) & 0.23 & 151.3 & $d_{36}=235$ & 198.6 & \cmark & \cite{Dmitriev1999} \\
E2 & \ce{LiB3O5} & $Pna2_1$ (33) & 0.10 & 0.825 & $d_{31},d_{32},d_{33}$ & 0.649 & \cmark & \cite{Nikogosyan2005,Roberts1992} \\
E3 & \ce{Ga4PbS7} & $Pmn2_1$ (31) & 0.19 & 17.49 & powder, $1.2\times$\ce{AgGaS2}$^{a}$ & 12.87 & \cmark & \cite{Li2015} \\
E4 & \ce{Ga4PbSe7} & $Pmn2_1$ (31) & 0.11 & 38.25 & powder, $3.3\times$\ce{AgGaS2}$^{a}$ & 21.34 & \xmark & \cite{Zheng2023} \\
E5 & \ce{Zn4B6O12S} & $I\bar{4}3m$ (217) & 0.12 & 0.726 & powder, $1.9\times$KDP$^{a}$ & 0.454 & \cmark & \cite{Zhou2021} \\
\bottomrule
\end{tabular}

\vspace{2pt}
\begin{minipage}{\textwidth}\footnotesize
$^{a}$Powder SHG is reported as an intensity ratio to a reference powder of similar particle size; since the intensity scales as $d^2$, $d_\mathrm{KP}^\mathrm{exp}$ is estimated as the reference $d_\mathrm{KP}$ (\ce{AgGaS2} 11.75, KDP 0.33~pm\,V$^{-1}$) multiplied by the square root of the ratio. These values are estimates; phase-matching conditions and particle size affect powder ratios.
\end{minipage}
\end{table}

The two crystals with complete measured tensors sit at opposite ends of the fronts. {\ce{CdGeAs2}} (E1), a chalcopyrite with one of the largest measured coefficients of any bulk crystal and a gap of 0.57~eV~\cite{Dmitriev1999}, lies at the narrow-gap end; the ensemble predicts 151~\pmV{} against a measured $d_\mathrm{KP}$ of 199~\pmV{}, within Eq.~(\ref{eq:criterion}). {\ce{LiB3O5}} (LBO, E2), the ultraviolet frequency-conversion crystal, lies at the wide-gap end; its prediction of 0.83~\pmV{} meets Eq.~(\ref{eq:criterion}) against the measured 0.65~\pmV{}~\cite{Nikogosyan2005,Roberts1992}. The fact that a screen of a general-purpose structure database places an infrared and an ultraviolet benchmark crystal on its fronts, each predicted within the criterion, is direct evidence that the fronts are populated by genuine NLO materials.

Three further crystals have been characterized by powder SHG. The isostructural $Pmn2_1$ pair {\ce{Ga4PbS7}} (E3) and {\ce{Ga4PbSe7}} (E4) have powder responses of about 1.2 and 3.3 times that of \ce{AgGaS2}~\cite{Li2015,Zheng2023}, and the cubic borate sulfide {\ce{Zn4B6O12S}} (E5) about 1.9 times that of KDP~\cite{Zhou2021}. Reduced to $d_\mathrm{KP}$ as described in Table~\ref{tab:exp}, these give 12.9, 21.3 and 0.45~\pmV{}, against predictions of 17.5, 38.2 and 0.73~\pmV{}; {\ce{Ga4PbS7}} and {\ce{Zn4B6O12S}} meet Eq.~(\ref{eq:criterion}), and {\ce{Ga4PbSe7}} is over-predicted by a factor of 1.8, a discrepancy comparable to the uncertainty of a powder estimate. All three were predicted with high confidence.

\subsection{Materials previously investigated by first-principles calculations}\label{sec:comp}

Seventy-two front members have a second-order response reported only from first principles, all in the high-throughput study of Trinquet et al.~\cite{Trinquet2025}, who combined active learning with DFPT over Alexandria and other databases to identify high-performance NLO materials; two of them, \ce{HPN2} polymorphs, were also examined by Cheng et al.~\cite{Cheng2025}, whose study of the nitridophosphates includes the experimentally observed $P2_12_12_1$ phase. Table~\ref{tab:comp} lists the members of this group that the present calculations confirm as promising NLO materials by the property criteria set out in Section~\ref{sec:novel}, and Figure~\ref{fig:map} maps their computed coefficients and HSE06 gaps together with those of the novel materials; the data for the whole group are given in the Supplementary Information.

The published and present coefficients rest on different theory and are not expected to coincide. DFPT obtains the static $\chi^{(2)}$ as a third derivative of the total energy with respect to a homogeneous electric field~\cite{Veithen2005}, evaluated on the local-density ground state and hence at its band gap. Our calculations evaluate $\chi^{(2)}$ as a sum over interband transitions~\cite{Lin1999,Aversa1995}, in which each term carries powers of the transition energy in its denominator, so a band gap underestimated by a semilocal functional inflates the coefficient. We correct for this with a scissor operator~\cite{Levine1989,Nastos2005}, a rigid upward shift of the conduction bands by $\Delta = E_g^\mathrm{HSE06} - E_g^\mathrm{PBE}$ that leaves the wavefunctions unchanged. The same treatment was used for the NOEMD training labels~\cite{Xie2023}. Coefficients from the two approaches therefore differ systematically, and Table~\ref{tab:comp} gives both. Beyond the coefficient, our calculations add the two quantities that decide whether a large response is usable: the HSE06 band gap, which sets the transparency window and is the usual indicator of the laser-damage threshold, and the birefringence at 1064~nm, which decides whether birefringent phase matching is possible. The gap correction is far from cosmetic: the PBE gaps of {\ce{NaNbN2}}, {\ce{LiHgPS4}} and {\ce{Mg(AlTe2)2}} (1.9--2.3~eV) lie below the two-photon energy of a 1064~nm pump (2.33~eV) and would restrict them to pumping near 2~\textmu m, whereas their HSE06 gaps of 3.1--3.3~eV place them among the wide-gap candidates.

\begin{table}[tbp]
\centering
\caption{Front members whose second-order response has been computed by Trinquet et al.\ with high-throughput density-functional perturbation theory (DFPT)~\cite{Trinquet2025}, and which the present calculations confirm as promising NLO materials, ordered by HSE06 band gap. Coefficients are Kurtz--Perry averages in pm\,V$^{-1}$: the ensemble prediction ($d_\mathrm{KP}^\mathrm{ML}$), the present scissor-corrected CASTEP value ($d_\mathrm{KP}^\mathrm{CASTEP}$) and the published DFPT value ($d_\mathrm{KP}^\mathrm{DFPT}$). The PBE and HSE06 band gaps (eV) and the birefringence $\Delta n$ at 1064~nm are from the present calculations; the difference between the two gaps is the scissor shift applied in the CASTEP calculation; $\Delta n$ vanishes by symmetry for cubic structures. IDs as in Table~\ref{tab:exp}.}\label{tab:comp}
\fontsize{9}{11}\selectfont
\setlength{\tabcolsep}{4.0pt}
\begin{tabular}{@{}l l l c r r r c c c@{}}
\toprule
ID & Material & Space group & $\sigma/\mu$ & $d_\mathrm{KP}^\mathrm{ML}$ & $d_\mathrm{KP}^\mathrm{CASTEP}$ & $d_\mathrm{KP}^\mathrm{DFPT}$ & $E_g^\mathrm{PBE}$ & $E_g^\mathrm{HSE}$ & $\Delta n$ \\
\midrule
P1 & \ce{Si2N2(NH)} & $Cmc2_1$ (36) & 0.17 & 1.39 & 0.670 & 1.55 & 5.04 & 6.29 & 0.044 \\
P2 & \ce{HPN2} & $I2_12_12_1$ (24) & 0.17 & 3.90 & 2.66 & 3.65 & 4.85 & 6.15 & 0.097 \\
P3 & \ce{Bi7O5F11} & $C2$ (5) & 0.24 & 6.04 & 0.531 & 0.865 & 4.31 & 5.17 & 0.115 \\
P4 & \ce{NaTaN2} & $I\bar{4}2d$ (122) & 0.39 & 10.73 & 7.73 & 7.75 & 2.79 & 4.10 & 0.122 \\
P5 & \ce{Li2BeGeS4} & $I\bar{4}$ (82) & 0.14 & 9.58 & 9.90 & 17.43 & 2.77 & 3.54 & 0.030 \\
P6 & \ce{NaNbN2} & $I\bar{4}2d$ (122) & 0.30 & 30.69 & 17.04 & 14.47 & 1.91 & 3.25 & 0.162 \\
P7 & \ce{LiHgPS4} & $I\bar{4}$ (82) & 0.16 & 17.14 & 18.67 & 33.44 & 2.30 & 3.23 & 0.048 \\
P8 & \ce{Mg(AlTe2)2} & $I\bar{4}$ (82) & 0.16 & 23.88 & 19.23 & 42.05 & 2.31 & 3.14 & 0.046 \\
P9 & \ce{Mg(GaTe2)2} & $I\bar{4}$ (82) & 0.13 & 77.19 & 54.59 & 127.2 & 1.65 & 2.17 & 0.095 \\
P10 & \ce{Si4OsP4} & $P1$ (1) & 0.25 & 32.29 & 15.64 & 24.51 & 1.50 & 2.14 & 0.083 \\
P11 & \ce{LiMgSb} & $F\bar{4}3m$ (216) & 0.16 & 17.34 & 24.47 & 49.31 & 1.61 & 1.94 & cubic \\
P12 & \ce{LiZnP} & $F\bar{4}3m$ (216) & 0.25 & 26.67 & 72.40 & 82.32 & 0.90 & 1.65 & cubic \\
P13 & \ce{CdAs2} & $Pna2_1$ (33) & 0.31 & 102.5 & 48.72 & 86.83 & 1.24 & 1.33 & 0.231 \\
\bottomrule
\end{tabular}
\end{table}

The ternary nitride {\ce{NaNbN2}} (P6, $I\bar{4}2d$) is among the strongest wide-gap materials in this group. Its HSE06 gap of 3.25~eV meets the 3.0~eV gap requirement, its computed coefficient of 17.0~\pmV{} is 1.45 times that of \ce{AgGaS2}, its birefringence of 0.162 permits phase matching, and it lies on the convex hull. Its isostructural tantalum analogue {\ce{NaTaN2}} (P4) has a 4.10~eV gap at 7.7~\pmV{}; with the novel nitride \ce{Na2HfWN4} of Section~\ref{sec:novel}, these make nitrides a recurring motif among the wide-gap materials on the fronts. The tetragonal $I\bar{4}$ compounds {\ce{LiHgPS4}} (P7) and {\ce{Mg(AlTe2)2}} (P8) combine gaps of 3.23 and 3.14~eV with coefficients of 18.7 and 19.2~\pmV{} and birefringences of 0.048 and 0.046, inside the 0.03--0.10 window that Xing and Chen identify as optimal for an infrared NLO crystal~\cite{XingChen2025}. {\ce{Mg(GaTe2)2}} (P9), the narrower-gap gallium member of the same family, which Trinquet et al.\ singled out as promising~\cite{Trinquet2025}, computes at 54.6~\pmV{}; its HSE06 gap of 2.17~eV places it in the long-wave infrared, and its birefringence of 0.095 lies inside the optimal window. The thiogermanate {\ce{Li2BeGeS4}} (P5, $I\bar{4}$) computes at 9.9~\pmV{} with a 3.54~eV gap, and its birefringence of 0.030 lies at the lower edge of the optimal window. In the long-wave infrared, {\ce{Si4OsP4}} (P10) and {\ce{CdAs2}} (P13) carry coefficients of 15.6 and 48.7~\pmV{} at gaps of 2.14 and 1.33~eV, and the cubic filled-tetrahedral (Nowotny--Juza) compounds {\ce{LiZnP}} (P12) and {\ce{LiMgSb}} (P11) compute at 72.4 and 24.5~\pmV{} with gaps of 1.65 and 1.94~eV, as candidates for quasi-phase matching.

At the wide-gap end the fronts deliver two nitrides containing N--H groups and an oxyfluoride. {\ce{HPN2}} in $I2_12_12_1$ (P2) and {\ce{Si2N2(NH)}} (P1) have HSE06 gaps of 6.15 and 6.29~eV, birefringences of 0.097 and 0.044, and coefficients of 8 and 2 times that of KDP; {\ce{Si2N2(NH)}} meets a deep-ultraviolet specification of a coefficient above that of KDP with a gap above 6.2~eV. The bismuth oxyfluoride {\ce{Bi7O5F11}} (P3, $C2$) computes at 0.53~\pmV{}, 1.6 times that of KDP, with a 5.17~eV gap and a birefringence of 0.115.

\subsection{Novel materials found by the ensemble and confirmed by first principles}\label{sec:novel}

\begin{figure}[tbp]
\centering
\includegraphics[width=0.82\textwidth]{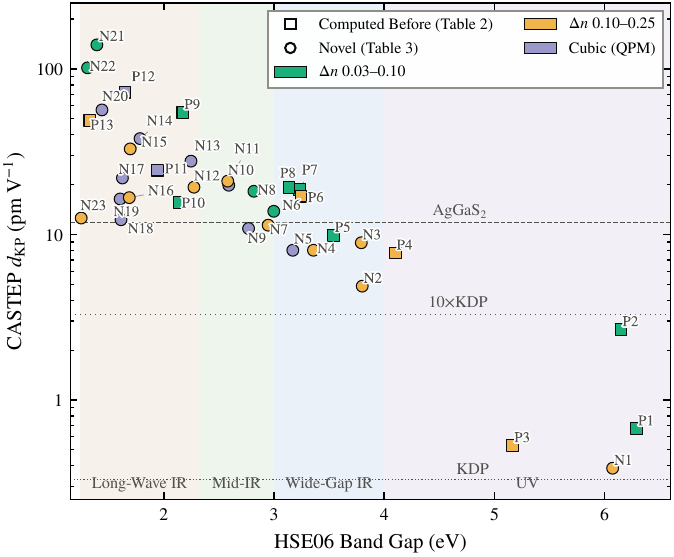}
\caption{Computed (CASTEP) coefficient against HSE06 band gap for the previously computed materials of Table~\ref{tab:comp} and the novel materials of Table~\ref{tab:novel}. Marker shape gives the table (squares: computed before; circles: novel) and color the birefringence at 1064~nm (green: optimal 0.03--0.10; orange: walk-off-limited 0.10--0.25; violet: cubic, quasi-phase matching only). The spectral windows of Section~\ref{sec:novel} are shaded; dashed and dotted lines mark the \ce{AgGaS2} reference (11.75~\pmV{}), ten times KDP and KDP. Labels are the IDs of Tables~\ref{tab:comp} and~\ref{tab:novel}.}
\label{fig:map}
\end{figure}

\begin{figure}[tbp]
\centering
\includegraphics[width=\textwidth]{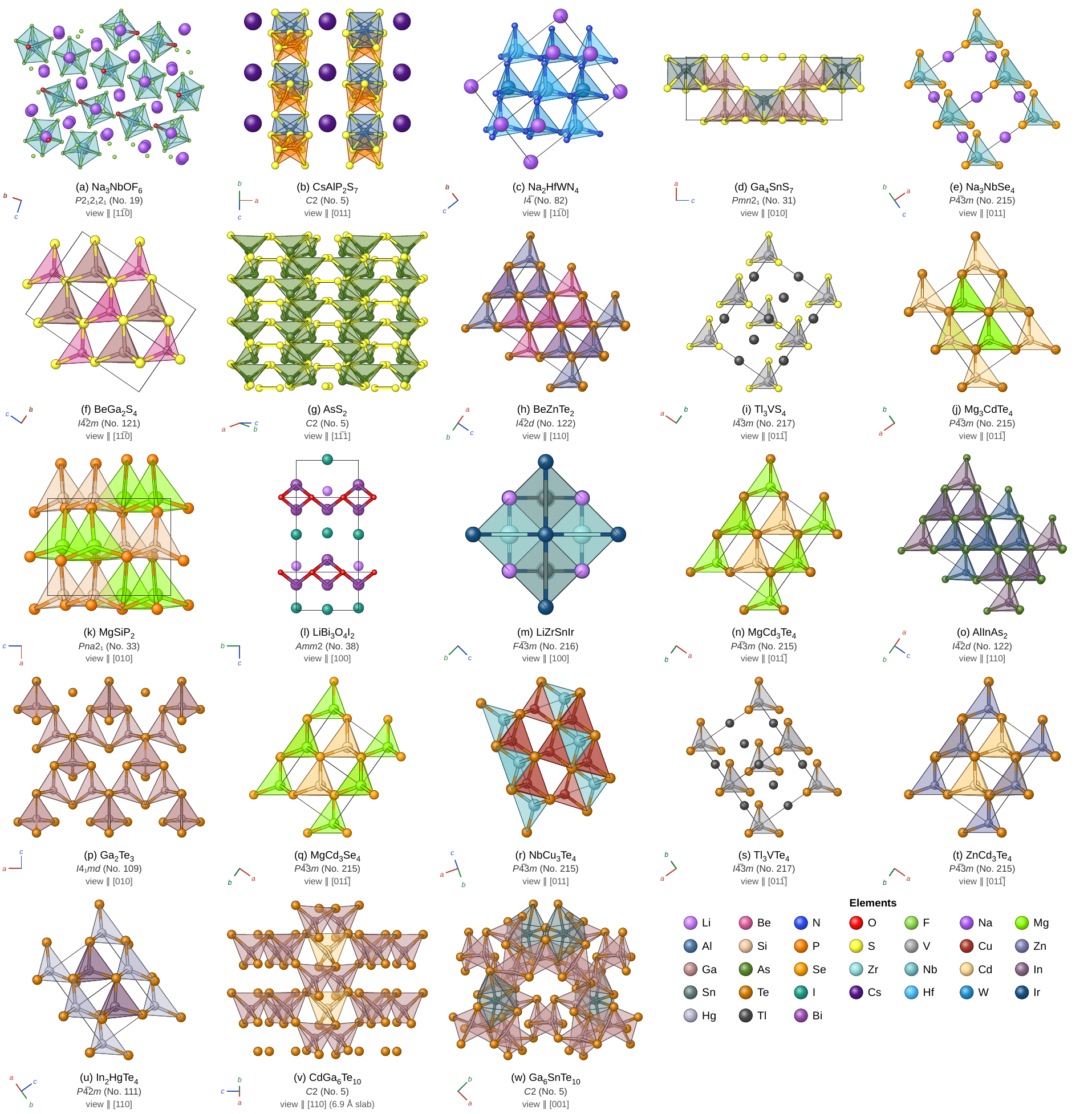}
\caption{Crystal structures of the novel materials of Table~\ref{tab:novel}; panels (a)--(w) correspond to N1--N23. The space group and viewing direction are given below each panel, coordination polyhedra are drawn around the cations, and the element colors are given in the key.}
\label{fig:structures}
\end{figure}

After the training-set members and the materials with a reported second-order response are set aside, 132 novel front members remain, structures that have not been considered for NLO applications before. Only some of them survive the compromise between conflicting properties that a functional NLO crystal must strike. The purpose of the screen is to find such materials, and we assess each novel structure on its computed properties alone, irrespective of how closely it was predicted. The review literature on infrared NLO crystals sets out an explicit specification~\cite{XingChen2025}: a coefficient larger than ten times that of KDP ($d_\mathrm{KP}>3.3$~\pmV{}), a band gap above roughly 3.0~eV which indicates a laser-damage threshold above that of \ce{AgGaS2}, and a birefringence between 0.03 and 0.10. We also report crystals with birefringences of 0.10--0.25, which remain usable at the cost of walk-off. We extend it to three further windows: coefficients of at least 0.9 times that of \ce{AgGaS2} with gaps of 2.33--3.0~eV, which remain free of two-photon absorption at 1064~nm; coefficients of at least that of \ce{AgGaS2} with gaps of 1.24--2.33~eV, for pumping near 2~\textmu m; and coefficients above that of KDP with gaps above 4~eV, in the ultraviolet. Cubic structures, whose birefringence vanishes by symmetry, are considered for quasi-phase-matched geometries only. By these criteria 23 of the novel front members are promising NLO materials (Table~\ref{tab:novel}, Figure~\ref{fig:map}); their crystal structures are shown in Figure~\ref{fig:structures}. Thirteen of them were predicted within Eq.~(\ref{eq:criterion}); the other ten were over-predicted by factors of 1.8 to 10.5, yet the calculations confirm coefficients between 1.2 times that of KDP and 2.8 times that of \ce{AgGaS2}. All 23 are ultraviolet or infrared materials: one has a gap of 6.07~eV, five have gaps of 3.0--3.8~eV, five of 2.33--3.0~eV and twelve of 1.24--2.33~eV; nine are cubic.

\begin{table}[tbp]
\centering
\caption{Novel front members that the present first-principles calculations identify as promising NLO materials, grouped by HSE06 band gap. $\times$\ce{AgGaS2} uses $d_\mathrm{KP}=11.75$~pm\,V$^{-1}$; $\lambda_\mathrm{cut}=1240/E_g^\mathrm{HSE}$ is the short-wavelength transparency edge (nm); $\Delta E_\mathrm{hull}$ in meV\,atom$^{-1}$. The Eq.~(\ref{eq:criterion}) column compares the prediction with the CASTEP value. IDs as in Table~\ref{tab:exp}.}\label{tab:novel}
\fontsize{8.5}{10.2}\selectfont
\setlength{\tabcolsep}{2.6pt}
\begin{tabular}{@{}l l l c r r c c r c r c@{}}
\toprule
ID & Material & Space group & $\sigma/\mu$ & $d_\mathrm{KP}^\mathrm{ML}$ & $d_\mathrm{KP}^\mathrm{CASTEP}$ & $\times$\ce{AgGaS2} & $E_g^\mathrm{HSE}$ & $\lambda_\mathrm{cut}$ & $\Delta n$ & $\Delta E_\mathrm{hull}$ & Eq.~(\ref{eq:criterion}) \\
\midrule
\addlinespace[2pt]\multicolumn{12}{l}{\textit{(a) Ultraviolet, $E_g\geq4$~eV}}\\
N1 & \ce{Na3NbOF6} & $P2_12_12_1$ (19) & 0.20 & 1.50 & 0.387 & 1.2$^{b}$ & 6.07 & 204 & 0.150 & 0.0 & \xmark \\
\addlinespace[2pt]\multicolumn{12}{l}{\textit{(b) Wide-gap infrared, $3.0\leq E_g<4$~eV}}\\
N2 & \ce{CsAlP2S7} & $C2$ (5) & 0.24 & 13.80 & 4.87 & 0.41 & 3.80 & 326 & 0.132 & 0.0 & \xmark \\
N3 & \ce{Na2HfWN4} & $I\bar{4}$ (82) & 0.23 & 9.91 & 8.90 & 0.76 & 3.79 & 327 & 0.136 & 0.0 & \cmark \\
N4 & \ce{Ga4SnS7} & $Pmn2_1$ (31) & 0.21 & 18.38 & 8.03 & 0.68 & 3.36 & 369 & 0.181 & 0.0 & \xmark \\
N5 & \ce{Na3NbSe4} & $P\bar{4}3m$ (215) & 0.58 & 11.81 & 8.02 & 0.68 & 3.17 & 391 & cubic & 0.0 & \cmark \\
N6 & \ce{Be(GaS2)2} & $I\bar{4}2m$ (121) & 0.22 & 17.79 & 13.80 & 1.17 & 3.00 & 414 & 0.046 & 0.0 & \cmark \\
\addlinespace[2pt]\multicolumn{12}{l}{\textit{(c) Mid-infrared, $2.33\leq E_g<3.0$~eV}}\\
N7 & \ce{AsS2} & $C2$ (5) & 0.27 & 23.01 & 11.37 & 0.97 & 2.95 & 421 & 0.150 & 0.0 & \xmark \\
N8 & \ce{BeZnTe2} & $I\bar{4}2d$ (122) & 0.16 & 22.61 & 18.22 & 1.55 & 2.82 & 440 & 0.062 & 9.2 & \cmark \\
N9 & \ce{Tl3VS4} & $I\bar{4}3m$ (217) & 0.39 & 19.34 & 10.86 & 0.92 & 2.77 & 448 & cubic & 8.4 & \xmark \\
N10 & \ce{Mg3CdTe4} & $P\bar{4}3m$ (215) & 0.09 & 16.43 & 19.82 & 1.69 & 2.59 & 479 & cubic & 2.4 & \cmark \\
N11 & \ce{MgSiP2} & $Pna2_1$ (33) & 0.15 & 30.68 & 20.98 & 1.79 & 2.58 & 481 & 0.181 & 1.2 & \cmark \\
\addlinespace[2pt]\multicolumn{12}{l}{\textit{(d) Long-wave infrared, $1.24\leq E_g<2.33$~eV}}\\
N12 & \ce{LiBi3O4I2} & $Amm2$ (38) & 0.19 & 18.61 & 19.28 & 1.64 & 2.27 & 545 & 0.168 & 1.2 & \cmark \\
N13 & \ce{LiZrSnIr} & $F\bar{4}3m$ (216) & 0.45 & 26.41 & 27.71 & 2.36 & 2.25 & 552 & cubic & 0.0 & \cmark \\
N14 & \ce{MgCd3Te4} & $P\bar{4}3m$ (215) & 0.10 & 41.79 & 37.92 & 3.23 & 1.78 & 695 & cubic & 2.4 & \cmark \\
N15 & \ce{AlInAs2} & $I\bar{4}2d$ (122) & 0.27 & 127.1 & 32.86 & 2.80 & 1.69 & 732 & 0.134 & 2.7 & \xmark \\
N16 & \ce{Ga2Te3} & $I4_1md$ (109) & 0.17 & 97.32 & 16.68 & 1.42 & 1.69 & 735 & 0.135 & 9.0 & \xmark \\
N17 & \ce{MgCd3Se4} & $P\bar{4}3m$ (215) & 0.13 & 21.42 & 21.92 & 1.87 & 1.62 & 764 & cubic & 3.7 & \cmark \\
N18 & \ce{NbCu3Te4} & $P\bar{4}3m$ (215) & 0.12 & 38.32 & 12.27 & 1.04 & 1.61 & 770 & cubic & 0.0 & \xmark \\
N19 & \ce{Tl3VTe4} & $I\bar{4}3m$ (217) & 0.35 & 172.3 & 16.38 & 1.39 & 1.60 & 774 & cubic & 5.4 & \xmark \\
N20 & \ce{ZnCd3Te4} & $P\bar{4}3m$ (215) & 0.07 & 54.29 & 56.50 & 4.81 & 1.44 & 862 & cubic & 6.9 & \cmark \\
N21 & \ce{In2HgTe4} & $P\bar{4}2m$ (111) & 0.06 & 128.8 & 139.6 & 11.88 & 1.39 & 891 & 0.055 & 4.0 & \cmark \\
N22 & \ce{Cd(Ga3Te5)2} & $C2$ (5) & 0.11 & 115.0 & 101.5 & 8.63 & 1.31 & 948 & 0.095 & 4.6 & \cmark \\
N23 & \ce{Ga6SnTe10} & $C2$ (5) & 0.12 & 104.9 & 12.56 & 1.07 & 1.25 & 992 & 0.188 & 1.1 & \xmark \\
\bottomrule
\end{tabular}

\vspace{2pt}
\begin{minipage}{\textwidth}\footnotesize
$^{b}$Multiple of KDP ($d_\mathrm{KP}=0.33$~pm\,V$^{-1}$).
\end{minipage}
\end{table}

Further novel members, among them {\ce{GaTe}}, {\ce{InTe}}, {\ce{Ga4PbTe7}} and {\ce{GaBiSe3}}, combine coefficients of 1.6--3.0 times that of \ce{AgGaS2} with gaps of 1.5--2.1~eV, but their birefringences of 0.29--0.45 exceed the usable window. Seventeen further novel front members meet the same property criteria but contain hydrogen: fifteen are complex metal hydrides and borohydrides, which are moisture-sensitive and thermally labile and are unlikely to be grown as optical-quality crystals, and the two polymorphs of the thioarsenite \ce{AsHS2} carry S--H groups whose stretching absorption near 3.9~\textmu m~\cite{Nakamoto2009} falls inside the infrared window for which they would be used. We do not report them as candidates; their computed properties are given in the Supplementary Information. Finally, several of the strongest infrared candidates are ordered variants of zinc-blende solid solutions or vacancy-ordered defect zinc blendes (N6, N8, N10, N14--N17 and N20--N23). Their properties depend on the cation or vacancy order being realized in synthesis, since the disordered alloys are cubic. For the non-cubic members, loss of order would remove the birefringence and with it birefringent phase matching. The cubic members are optically isotropic in either case, and for them order affects only the computed $d_\mathrm{KP}$ and HSE06 gap.

\subsubsection{The ultraviolet end}\label{sec:uv}

{\ce{Na3NbOF6}} (N1, $P2_12_12_1$) is the only novel ultraviolet candidate. Its HSE06 gap of 6.07~eV places the transparency edge near 204~nm, its coefficient of 0.39~\pmV{} is 1.2 times that of KDP, its birefringence of 0.150 permits phase matching, and it lies on the hull. It is built on a seven-coordinate $d^0$ \ce{[NbOF6]} unit with one short Nb--O bond, a variant of the classical second-order-active $d^0$ oxyfluoride motif. With {\ce{HPN2}}, {\ce{Si2N2(NH)}} and {\ce{Bi7O5F11}} of Section~\ref{sec:comp}, it forms the ultraviolet end of the materials reported here.

\subsubsection{Wide-gap infrared candidates}\label{sec:wide}

{\ce{Na2HfWN4}} (N3, $I\bar{4}$) combines an HSE06 gap of 3.79~eV, well above the 3.0~eV gap requirement, with a computed coefficient of 8.90~\pmV{}, 0.76 times that of \ce{AgGaS2} and 27 times that of KDP; its birefringence of 0.136 lies in the usable band, and it lies on the convex hull. Ternary and quaternary nitrides remain under-explored as NLO materials relative to oxides and chalcogenides, and {\ce{Na2HfWN4}} combines a $d^0$ transition-metal center with an anion more polarizable than oxygen while retaining a wide gap; with {\ce{NaNbN2}} and {\ce{NaTaN2}} (Section~\ref{sec:comp}) it suggests that the nitrides, rather than any single structure, are a productive chemical direction.

{\ce{Be(GaS2)2}} (N6, $I\bar{4}2m$) is the only wide-gap novel candidate whose birefringence, 0.046, lies inside the optimal window. It computes at 13.8~\pmV{}, 1.17 times that of \ce{AgGaS2}, with a gap of 3.00~eV exactly at the 3.0~eV gap requirement, and lies on the hull. It is the beryllium member of the \ce{AGa2S4} thiogallate family, whose mercury member \ce{HgGa2S4} is an established infrared NLO crystal with measured coefficients $d_{36}=1.8$ and $d_{31}=0.6$ times $d_{36}$(\ce{AgGaS2})~\cite{Badikov1980}, corresponding to $d_\mathrm{KP}\approx22$~\pmV{}. Both the zinc and mercury members have also been studied computationally~\cite{Yalikun2019}. Relative to \ce{HgGa2S4}, \ce{Be(GaS2)2} trades part of the coefficient for a wider gap.

{\ce{Ga4SnS7}} in $Pmn2_1$ (N4), with a gap of 3.36~eV, a coefficient of 8.03~\pmV{} and a birefringence of 0.181, is isostructural with the measured crystals {\ce{Ga4PbS7}} and {\ce{Ga4PbSe7}} of Section~\ref{sec:exp}; the second-order response of this compound has been measured only for its $Pc$ polymorph~\cite{Luo2014}. {\ce{CsAlP2S7}} (N2, $C2$), with a gap of 3.80~eV and a coefficient of 4.87~\pmV{}, is the aluminum analogue of the thiophosphate \ce{CsInP2S7}, whose powder response is about 1.1 times that of \ce{AgGaS2}~\cite{Luo2024}; replacing indium by aluminum widens the gap at the cost of the coefficient. The cubic {\ce{Na3NbSe4}} (N5) meets the gap requirement at 3.17~eV with a coefficient of 8.02~\pmV{} and is the only wide-gap candidate for quasi-phase-matched geometries.

\subsubsection{Mid-infrared candidates pumpable at 1064~nm}\label{sec:mid}

{\ce{MgSiP2}} in $Pna2_1$ (N11) computes at 21.0~\pmV{}, 1.79 times that of \ce{AgGaS2}, with a gap of 2.58~eV and a birefringence of 0.181. Its chalcopyrite polymorph is an established infrared NLO crystal~\cite{He2023}; the orthorhombic polymorph surfaced here lies only 1.2~meV\,atom$^{-1}$ above the hull. {\ce{BeZnTe2}} (N8, $I\bar{4}2d$) computes at 18.2~\pmV{} with a 2.82~eV gap and a birefringence of 0.062, inside the optimal window; its linear optical response appears in a computed refractive-index dataset~\cite{Trinquet2025fd}, but its second-order response has not been reported. The cubic {\ce{Mg3CdTe4}} (N10) computes at 19.8~\pmV{} with a 2.59~eV gap. {\ce{AsS2}} (N7, $C2$), at 11.4~\pmV{} with a 2.95~eV gap and a birefringence of 0.150, falls within 3\% of the \ce{AgGaS2} reference and 0.05~eV of the 3.0~eV gap requirement. Its realization is uncertain: the only \ce{AsS2} phase made so far, a different $P2_1$ modification, forms above 6~GPa and melts near 470~K~\cite{Bolotina2014}, and the zero hull energy of the $C2$ polymorph, computed without a dispersion correction for a layered solid, should be read with caution. The cubic {\ce{Tl3VS4}} (N9), a known compound~\cite{Crevecoeur1964} whose second-order response has not been reported, computes at 10.9~\pmV{} with a 2.77~eV gap.

\subsubsection{Long-wave infrared candidates}\label{sec:longwave}

{\ce{In2HgTe4}} (N21, $P\bar{4}2m$) and {\ce{Cd(Ga3Te5)2}} (N22, $C2$) carry the largest coefficients among the novel materials, 139.6 and 101.5~\pmV{}, 11.9 and 8.6 times that of \ce{AgGaS2}. Both have birefringences inside the optimal window (0.055 and 0.095), and their HSE06 gaps of 1.39 and 1.31~eV leave them free of two-photon absorption under 2~\textmu m pumping. A family of ordered zinc-blende chalcogenides in $P\bar{4}3m$ shows the gap--coefficient trade-off within one structure type: from {\ce{ZnCd3Te4}} (N20) through {\ce{MgCd3Te4}} (N14) to {\ce{Mg3CdTe4}} (N10), substituting magnesium first for zinc and then for cadmium widens the gap from 1.44 through 1.78 to 2.59~eV and lowers the computed coefficient from 56.5 through 37.9 to 19.8~\pmV{}, and {\ce{MgCd3Se4}} (N17) computes at 21.9~\pmV{} with a 1.62~eV gap. Being cubic, they are candidates for orientation-patterned quasi-phase matching of the kind established for GaP~\cite{Insero2016}. The bismuth oxide iodide {\ce{LiBi3O4I2}} (N12, $Amm2$) combines the stereochemically active 6$s^2$ lone pair of \ce{Bi^3+}, one of the most reliable motifs for a large second-order response~\cite{Halasyamani1998}, with the highly polarizable iodide anion, and computes at 19.3~\pmV{} with a 2.27~eV gap and a birefringence of 0.168. The cubic {\ce{LiZrSnIr}} (N13) computes at 27.7~\pmV{} with a 2.25~eV gap; as an 18-electron quaternary Heusler compound it belongs to a class for which HSE06 gaps can exceed the measured ones substantially (for the half-Heusler \ce{NbFeSb}, 1.32~eV computed here against 0.51~eV estimated from its electrical conductivity~\cite{He2016}), so its gap is best read as an upper bound. The chalcopyrite-type {\ce{AlInAs2}} (N15), the defect zinc blende {\ce{Ga2Te3}} in $I4_1md$ (N16) and {\ce{Ga6SnTe10}} (N23) compute at 32.9, 16.7 and 12.6~\pmV{}, 2.8, 1.4 and 1.1 times that of \ce{AgGaS2}, with gaps of 1.69, 1.69 and 1.25~eV and birefringences of 0.134, 0.135 and 0.188. The cubic sulvanite-type {\ce{NbCu3Te4}} (N18), a known compound~\cite{Hulliger1961,Delgado2009} whose second-order response has not been reported, and {\ce{Tl3VTe4}} (N19) compute at 12.3 and 16.4~\pmV{} with gaps of 1.61 and 1.60~eV.

\subsection{Limitations}\label{sec:limitations}

This work has several limitations. We have not computed the full transparency range, so coverage of the 3--5~\textmu m and 8--12~\textmu m atmospheric windows rests only on the electronic gap and leaves vibrational absorption unassessed, nor have we assessed growth habit or chemical stability beyond the qualitative arguments of Section~\ref{sec:novel}. Thermodynamic accessibility is assessed solely through the energy above the convex hull; all materials of Table~\ref{tab:novel} lie within 10~meV\,atom$^{-1}$ of it, and nine exactly on it. For the ordered alloy and defect zinc-blende candidates, accessibility further depends on whether the cation or vacancy order survives synthesis.

The fronts are built on the PBE direct band gap, which underestimates gaps and is not the quantity that determines transparency; every transparency statement in this paper is therefore made on the HSE06 gap computed at the validation stage. We report the birefringence, which establishes whether phase matching is possible in principle, but have not computed phase-matching angles, acceptance bandwidths or geometry-specific effective coefficients.

The computed coefficients are static-limit, independent-particle values with a scissor correction; they omit local-field and excitonic effects, and calculations with other methods, such as the DFPT values of Table~\ref{tab:comp}, can differ from them substantially, so absolute values carry a method-dependent uncertainty. The computed birefringences agree with an independent calculation (median ratio 0.99 over the 14 structures in common with ref.~\cite{Trinquet2025fd}). Thirteen structures relaxed to a space group different from their Alexandria entry; the relaxed space group is used when it is reproduced from the Alexandria structure at a looser symmetry tolerance.

\section{Conclusions}\label{sec:conclusion}


We have shown that an ensemble of eleven ALIGNN models, trained on the NOEMD database with the Kurtz--Perry coefficient as a single scalar target, can be deployed to screen a large general-purpose materials database for second-order NLO crystals, and that the confidence measure carried by every prediction is informative. Filtering to stable, non-centrosymmetric structures yielded 67,619 candidates, which were divided into non-cubic and cubic subsets; Pareto fronts of three ranks of predicted coefficient against band gap, built over the full and the high-confidence set of each, reduced these to 359 front members.

The fronts reproduce their training-set members without exception and recover measured NLO crystals from both ends of the trade-off, among them \ce{CdGeAs2} and \ce{LiB3O5}, close to their measured coefficients. For thirteen front members whose response had been computed before by density-functional perturbation theory, our scissor-corrected calculations add the HSE06 band gaps and birefringences that decide whether a large coefficient is usable, and confirm them as promising NLO materials, from the wide-gap nitrides \ce{NaNbN2} and \ce{NaTaN2} to the ultraviolet \ce{Si2N2(NH)}.

Among the front members never studied for their second-order response, first-principles calculations identify 23 promising infrared and ultraviolet NLO materials. They include the nitride \ce{Na2HfWN4}, which joins \ce{NaNbN2} and \ce{NaTaN2} in making nitrides a productive direction; \ce{Be(GaS2)2}, the only wide-gap candidate whose birefringence lies in the optimal window; the mid-infrared materials \ce{MgSiP2} ($Pna2_1$) and \ce{BeZnTe2}; the long-wave infrared tellurides \ce{In2HgTe4} and \ce{Cd(Ga3Te5)2}, the largest coefficients among the novel materials; a family of ordered zinc-blende chalcogenides for quasi-phase matching; and the ultraviolet oxyfluoride \ce{Na3NbOF6}. Several of the strongest infrared candidates are ordered variants of zinc-blende alloys, whose usefulness depends on that order surviving synthesis.

The screen also shows its limits: it delivers no novel deep-ultraviolet material with a phase-matchable birefringence, and wide-gap chemistries such as borates are where additional training data would most improve the next iteration.

\section*{Data availability}
The trained eleven-model ensemble and a command-line tool for predicting $d_\mathrm{KP}$ are available at \url{https://github.com/theyomn/alignn_nlo}. The first-principles results underlying Tables~\ref{tab:comp} and~\ref{tab:novel} and the computed tensors are provided as Supplementary Information; the sources of the measured coefficients are given in Table~\ref{tab:exp}.

\section*{Acknowledgements}
This work was supported by the Russian Science Foundation [grant number 24-43-00162].

\section*{CRediT authorship contribution statement}
\textbf{Yomn Alkabakibi:} Conceptualization, Methodology, Software, Formal analysis, Writing -- original draft. \textbf{Abudukadi Tudi:} Validation. \textbf{Artem R. Oganov:} Conceptualization, Methodology, Writing -- review \& editing, Supervision.

\section*{Declaration of competing interest}
The authors declare no conflicts of interest.

\bibliographystyle{elsarticle-num-cjsc}
\bibliography{references}

@book{Boyd2020,
  author    = {Boyd, R. W.},
  title     = {Nonlinear Optics},
  edition   = {4th},
  publisher = {Academic Press},
  address   = {London},
  year      = {2020}
}

@article{Sirleto2023,
  author  = {Sirleto, L. and Righini, G. C.},
  title   = {An introduction to nonlinear integrated photonics devices: nonlinear effects and materials},
  journal = {Micromachines},
  volume  = {14},
  pages   = {604},
  year    = {2023}
}

@book{Nye1985,
  author    = {Nye, J. F.},
  title     = {Physical Properties of Crystals: Their Representation by Tensors and Matrices},
  publisher = {Oxford University Press},
  address   = {Oxford},
  year      = {1985}
}

@article{Halasyamani1998,
  author  = {Halasyamani, P. S. and Poeppelmeier, K. R.},
  title   = {Noncentrosymmetric oxides},
  journal = {Chem. Mater.},
  volume  = {10},
  pages   = {2753--2769},
  year    = {1998}
}

@article{Jackson1997,
  author  = {Jackson, A. G. and Ohmer, M. C. and LeClair, S. R.},
  title   = {Relationship of the second order nonlinear optical coefficient to energy gap in inorganic non-centrosymmetric crystals},
  journal = {Infrared Phys. Technol.},
  volume  = {38},
  pages   = {233--244},
  year    = {1997},
  doi     = {10.1016/S1350-4495(97)00017-0}
}

@article{Kang2022,
  author  = {Kang, L. and Lin, Z.},
  title   = {Deep-ultraviolet nonlinear optical crystals: concept development and materials discovery},
  journal = {Light Sci. Appl.},
  volume  = {11},
  pages   = {201},
  year    = {2022},
  doi     = {10.1038/s41377-022-00899-1}
}

@article{Rashkeev1998,
  author  = {Rashkeev, S. N. and Lambrecht, W. R. L. and Segall, B.},
  title   = {Efficient ab initio method for the calculation of frequency-dependent second-order optical response in semiconductors},
  journal = {Phys. Rev. B},
  volume  = {57},
  pages   = {3905--3919},
  year    = {1998}
}

@article{Aversa1995,
  author  = {Aversa, C. and Sipe, J. E.},
  title   = {Nonlinear optical susceptibilities of semiconductors: results with a length-gauge analysis},
  journal = {Phys. Rev. B},
  volume  = {52},
  pages   = {14636--14645},
  year    = {1995}
}

@article{Xie2023,
  author  = {Xie, C. and Tikhonov, E. and Chu, D. and Wu, M. and Kruglov, I. and Pan, S. and Yang, Z.},
  title   = {A prediction-driven database to enable rapid discovery of nonlinear optical materials},
  journal = {Sci. China Mater.},
  volume  = {66},
  pages   = {4473--4479},
  year    = {2023}
}

@article{An2025,
  author  = {An, R. and Wang, H. and Xie, C. and Wu, M. and Chu, D. and Jin, W. and Li, J. and Pan, S. and Yang, Z.},
  title   = {New ways to discover novel nonlinear optical materials: scaling machine learning with chemical descriptors information},
  journal = {Small},
  volume  = {21},
  pages   = {2500540},
  year    = {2025}
}

@article{Trinquet2024,
  author  = {Trinquet, V. and Naccarato, F. and Brunin, G. and Petretto, G. and Wirtz, L. and Hautier, G. and Rignanese, G.-M.},
  title   = {Second-harmonic generation tensors from high-throughput density-functional perturbation theory},
  journal = {Sci. Data},
  volume  = {11},
  pages   = {757},
  year    = {2024}
}

@misc{Alkabakibi2025,
  author = {Alkabakibi, Y. and Xie, C. and Oganov, A. R.},
  title  = {Graph neural network prediction of nonlinear optical properties},
  note   = {arXiv:2504.19987},
  year   = {2025},
  doi    = {10.48550/arXiv.2504.19987}
}

@article{Choudhary2021,
  author  = {Choudhary, K. and DeCost, B.},
  title   = {Atomistic line graph neural network for improved materials property predictions},
  journal = {npj Comput. Mater.},
  volume  = {7},
  pages   = {185},
  year    = {2021}
}

@article{Kurtz1968,
  author  = {Kurtz, S. K. and Perry, T. T.},
  title   = {A powder technique for the evaluation of nonlinear optical materials},
  journal = {J. Appl. Phys.},
  volume  = {39},
  pages   = {3798--3813},
  year    = {1968}
}

@article{Schmidt2023,
  author  = {Schmidt, J. and Hoffmann, N. and Wang, H.-C. and Borlido, P. and Carri{\c{c}}o, P. J. M. A. and Cerqueira, T. F. T. and Botti, S. and Marques, M. A. L.},
  title   = {Machine-learning-assisted determination of the global zero-temperature phase diagram of materials},
  journal = {Adv. Mater.},
  volume  = {35},
  pages   = {2210788},
  year    = {2023}
}

@article{Schmidt2021,
  author  = {Schmidt, J. and Pettersson, L. and Verdozzi, C. and Botti, S. and Marques, M. A. L.},
  title   = {Crystal graph attention networks for the prediction of stable materials},
  journal = {Sci. Adv.},
  volume  = {7},
  pages   = {eabi7948},
  year    = {2021}
}

@article{Ong2013,
  author  = {Ong, S. P. and Richards, W. D. and Jain, A. and Hautier, G. and Kocher, M. and Cholia, S. and Gunter, D. and Chevrier, V. L. and Persson, K. A. and Ceder, G.},
  title   = {Python Materials Genomics (pymatgen): a robust, open-source python library for materials analysis},
  journal = {Comput. Mater. Sci.},
  volume  = {68},
  pages   = {314--319},
  year    = {2013}
}

@article{Davies2016,
  author  = {Davies, D. W. and Butler, K. T. and Jackson, A. J. and Morris, A. and Frost, J. M. and Skelton, J. M. and Walsh, A.},
  title   = {Computational screening of all stoichiometric inorganic materials},
  journal = {Chem},
  volume  = {1},
  pages   = {617--627},
  year    = {2016}
}

@article{Sun2016,
  author  = {Sun, W. and Dacek, S. T. and Ong, S. P. and Hautier, G. and Jain, A. and Richards, W. D. and Gamst, A. C. and Persson, K. A. and Ceder, G.},
  title   = {The thermodynamic scale of inorganic crystalline metastability},
  journal = {Sci. Adv.},
  volume  = {2},
  pages   = {e1600225},
  year    = {2016}
}

@article{Gopakumar2018,
  author  = {Gopakumar, A. M. and Balachandran, P. V. and Xue, D. and Gubernatis, J. E. and Lookman, T.},
  title   = {Multi-objective optimization for materials discovery via adaptive design},
  journal = {Sci. Rep.},
  volume  = {8},
  pages   = {3738},
  year    = {2018}
}

@article{Clark2005,
  author  = {Clark, S. J. and Segall, M. D. and Pickard, C. J. and Hasnip, P. J. and Probert, M. I. J. and Refson, K. and Payne, M. C.},
  title   = {First principles methods using {CASTEP}},
  journal = {Z. Kristallogr.},
  volume  = {220},
  pages   = {567--570},
  year    = {2005}
}

@article{Heyd2003,
  author  = {Heyd, J. and Scuseria, G. E. and Ernzerhof, M.},
  title   = {Hybrid functionals based on a screened {Coulomb} potential},
  journal = {J. Chem. Phys.},
  volume  = {118},
  pages   = {8207--8215},
  year    = {2003},
  note    = {erratum J. Chem. Phys. 124, 219906 (2006)}
}

@article{XingChen2025,
  author  = {Xing, G. and Chen, B.},
  title   = {{AgGaS$_2$} and derivatives: design, synthesis, and optical properties},
  journal = {Nanomaterials},
  volume  = {15},
  pages   = {147},
  year    = {2025},
  doi     = {10.3390/nano15020147}
}

@article{Zondy1997,
  author  = {Zondy, J.-J. and Touahri, D. and Acef, O.},
  title   = {Absolute value of the $d_{36}$ nonlinear coefficient of {AgGaS$_2$}: prospect for a low-threshold doubly resonant oscillator-based 3:1 frequency divider},
  journal = {J. Opt. Soc. Am. B},
  volume  = {14},
  pages   = {2481--2497},
  year    = {1997}
}

@book{Dmitriev1999,
  author    = {Dmitriev, V. G. and Gurzadyan, G. G. and Nikogosyan, D. N.},
  title     = {Handbook of Nonlinear Optical Crystals},
  edition   = {3rd},
  publisher = {Springer},
  address   = {Berlin},
  year      = {1999}
}

@article{Miller1964,
  author  = {Miller, R. C.},
  title   = {Optical second harmonic generation in piezoelectric crystals},
  journal = {Appl. Phys. Lett.},
  volume  = {5},
  pages   = {17--19},
  year    = {1964}
}

@article{Insero2016,
  author  = {Insero, G. and Clivati, C. and D'Ambrosio, D. and De Natale, P. and Santambrogio, G. and Schunemann, P. G. and Zondy, J.-J. and Borri, S.},
  title   = {Difference frequency generation in the mid-infrared with orientation-patterned gallium phosphide crystals},
  journal = {Opt. Lett.},
  volume  = {41},
  pages   = {5114--5117},
  year    = {2016}
}

@article{Luo2014,
  author  = {Luo, Z.-Z. and Lin, C.-S. and Cui, H.-H. and Zhang, W.-L. and Zhang, H. and He, Z.-Z. and Cheng, W.-D.},
  title   = {{SHG} materials {SnGa$_4$Q$_7$} ({Q} = {S}, {Se}) appearing with large conversion efficiencies, high damage thresholds, and wide transparencies in the mid-infrared region},
  journal = {Chem. Mater.},
  volume  = {26},
  pages   = {2743--2749},
  year    = {2014},
  doi     = {10.1021/cm5006955}
}

@article{Li2015,
  author  = {Li, X. and Kang, L. and Li, C. and Lin, Z. and Yao, J. and Wu, Y.},
  title   = {{PbGa$_4$S$_7$}: a wide-gap nonlinear optical material},
  journal = {J. Mater. Chem. C},
  volume  = {3},
  pages   = {3060--3067},
  year    = {2015},
  doi     = {10.1039/C4TC02992E}
}

@article{Zheng2023,
  author  = {Zheng, Z.-X. and Qiu, Z.-X. and Xie, C.-H. and others},
  title   = {Remarkable phase-matchable second-harmonic generation realized by strong polarities of [{PbSe$_3$}] and [{GaSe$_4$}] functional motifs in {PbGa$_4$Se$_7$}},
  journal = {Sci. China Mater.},
  volume  = {66},
  pages   = {2795--2802},
  year    = {2023},
  doi     = {10.1007/s40843-022-2417-2}
}

@article{Nyiri2026,
  author  = {Nyiri, Aubrey G. J. and Waters, Michael J. and Rondinelli, James M.},
  title   = {Normalized Descriptor for Unbiased Screening of Second-Order Nonlinear Optical Materials},
  journal = {ACS Photonics},
  volume  = {13},
  number  = {5},
  pages   = {1438--1445},
  year    = {2026},
  doi     = {10.1021/acsphotonics.5c02758}
}

@article{Phillips1969,
  author  = {Phillips, J. C. and Van Vechten, J. A.},
  title   = {Nonlinear Optical Susceptibilities of Covalent Crystals},
  journal = {Phys. Rev.},
  volume  = {183},
  number  = {3},
  pages   = {709--711},
  year    = {1969},
  doi     = {10.1103/PhysRev.183.709}
}

@article{Levine1973,
  author  = {Levine, B. F.},
  title   = {Bond-Charge Calculation of Nonlinear Optical Susceptibilities for Various Crystal Structures},
  journal = {Phys. Rev. B},
  volume  = {7},
  number  = {6},
  pages   = {2600--2626},
  year    = {1973},
  doi     = {10.1103/PhysRevB.7.2600}
}

@article{Moss1985,
  author  = {Moss, T. S.},
  title   = {Relations between the Refractive Index and Energy Gap of Semiconductors},
  journal = {Phys. Status Solidi B},
  volume  = {131},
  number  = {2},
  pages   = {415--427},
  year    = {1985},
  doi     = {10.1002/pssb.2221310202}
}

@article{Taghizadeh2021,
  author  = {Taghizadeh, Alireza and Thygesen, Kristian S. and Pedersen, Thomas G.},
  title   = {Two-Dimensional Materials with Giant Optical Nonlinearities near the Theoretical Upper Limit},
  journal = {ACS Nano},
  volume  = {15},
  number  = {4},
  pages   = {7155--7167},
  year    = {2021},
  doi     = {10.1021/acsnano.1c00344}
}

@article{TanRappe2019,
  author  = {Tan, Liang Z. and Rappe, Andrew M.},
  title   = {Upper limit on shift current generation in extended systems},
  journal = {Phys. Rev. B},
  volume  = {100},
  number  = {8},
  pages   = {085102},
  year    = {2019},
  doi     = {10.1103/PhysRevB.100.085102}
}

@article{Trinquet2025,
  author  = {Trinquet, V. and Evans, M. L. and Rignanese, G.-M.},
  title   = {Accelerating the discovery of high-performance nonlinear optical materials using active learning and high-throughput screening},
  journal = {J. Mater. Chem. C},
  volume  = {13},
  pages   = {18197--18212},
  year    = {2025},
  doi     = {10.1039/d5tc01335f}
}

@article{Trinquet2025fd,
  author  = {Trinquet, V. and Evans, M. L. and Hargreaves, C. J. and De Breuck, P.-P. and Rignanese, G.-M.},
  title   = {Optical materials discovery and design with federated databases and machine learning},
  journal = {Faraday Discuss.},
  volume  = {256},
  pages   = {459--482},
  year    = {2025},
  doi     = {10.1039/d4fd00092g}
}

@article{Cheng2025,
  author  = {Cheng, X. and Trinquet, V. and Ding, B. and Rignanese, G.-M. and Gonze, X. and Deng, S.},
  title   = {Second-harmonic generation response in nitridophosphates {MP$_2$N$_4$} ({M} = {Ge}, {Sn}, {Pb}) and the role of stereochemically active lone pairs},
  journal = {Chem. Mater.},
  volume  = {37},
  pages   = {3709--3719},
  year    = {2025}
}

@article{He2023,
  author  = {He, J. and Guan, Y. and Trinquet, V. and Brunin, G. and Wang, K. and Robinson, R. and Zu, R. and Yoshida, S. and Lee, S. H. and Wang, Y. and Zhu, Y. and Rignanese, G.-M. and Mao, Z. and Gopalan, V.},
  title   = {{MgSiP$_2$}: an infrared nonlinear optical crystal with a large non-resonant phase-matchable second harmonic coefficient and high laser damage threshold},
  journal = {Adv. Opt. Mater.},
  volume  = {11},
  pages   = {2301060},
  year    = {2023},
  doi     = {10.1002/adom.202301060}
}

@article{Luo2024,
  author  = {Luo, M. and Li, X. and Jiang, X. and Lin, Z. and Zhou, Z.},
  title   = {The compatibly large nonlinear optical effect and high laser-induced damage threshold in a thiophosphate {CsInP$_2$S$_7$} constructed with {[P$_2$S$_7$]$^{4-}$} and {[InS$_6$]$^{9-}$}},
  journal = {Chin. Chem. Lett.},
  volume  = {35},
  pages   = {109108},
  year    = {2024},
  doi     = {10.1016/j.cclet.2023.109108}
}

@article{Yalikun2019,
  author  = {Yalikun, A. and Lee, M.-H. and Mamat, M.},
  title   = {Theoretical investigation on the promotion of second harmonic generation from chalcopyrite family {A$^{\rm I}$GaS$_2$} to {A$^{\rm II}$Ga$_2$S$_4$}},
  journal = {RSC Adv.},
  volume  = {9},
  pages   = {41861--41867},
  year    = {2019},
  doi     = {10.1039/c9ra09109b}
}

@article{Zhou2021,
  author  = {Zhou, W. and Yao, W.-D. and Tang, R.-L. and Xue, H. and Guo, S.-P.},
  title   = {Second-order nonlinear optical and photoelectric properties of {Zn$_4$B$_6$O$_{12}$S}},
  journal = {J. Alloys Compd.},
  volume  = {867},
  pages   = {158879},
  year    = {2021}
}

@book{Nikogosyan2005,
  author    = {Nikogosyan, D. N.},
  title     = {Nonlinear Optical Crystals: A Complete Survey},
  publisher = {Springer},
  address   = {New York},
  year      = {2005}
}

@article{Roberts1992,
  author  = {Roberts, D. A.},
  title   = {Simplified characterization of uniaxial and biaxial nonlinear optical crystals: a plea for standardization of nomenclature and conventions},
  journal = {IEEE J. Quantum Electron.},
  volume  = {28},
  pages   = {2057--2074},
  year    = {1992}
}

@article{He2016,
  author  = {He, R. and Kraemer, D. and Mao, J. and Zeng, L. and Jie, Q. and Lan, Y. and Li, C. and Shuai, J. and Kim, H. S. and Liu, Y. and Broido, D. and Chu, C.-W. and Chen, G. and Ren, Z.},
  title   = {Achieving high power factor and output power density in p-type half-Heuslers {Nb$_{1-x}$Ti$_x$FeSb}},
  journal = {Proc. Natl. Acad. Sci. U.S.A.},
  volume  = {113},
  pages   = {13576--13581},
  year    = {2016},
  doi     = {10.1073/pnas.1617663113}
}

@article{Perdew1996,
  author  = {Perdew, J. P. and Burke, K. and Ernzerhof, M.},
  title   = {Generalized gradient approximation made simple},
  journal = {Phys. Rev. Lett.},
  volume  = {77},
  pages   = {3865--3868},
  year    = {1996}
}

@article{Rappe1990,
  author  = {Rappe, A. M. and Rabe, K. M. and Kaxiras, E. and Joannopoulos, J. D.},
  title   = {Optimized pseudopotentials},
  journal = {Phys. Rev. B},
  volume  = {41},
  pages   = {1227--1230},
  year    = {1990}
}

@article{Lin1993,
  author  = {Lin, J. S. and Qteish, A. and Payne, M. C. and Heine, V.},
  title   = {Optimized and transferable nonlocal separable \textit{ab initio} pseudopotentials},
  journal = {Phys. Rev. B},
  volume  = {47},
  pages   = {4174--4180},
  year    = {1993}
}

@phdthesis{Lee1996,
  author  = {Lee, M.-H.},
  title   = {Advanced pseudopotentials for large scale electronic structure calculations},
  school  = {University of Cambridge},
  year    = {1996}
}

@article{Monkhorst1976,
  author  = {Monkhorst, H. J. and Pack, J. D.},
  title   = {Special points for Brillouin-zone integrations},
  journal = {Phys. Rev. B},
  volume  = {13},
  pages   = {5188--5192},
  year    = {1976}
}

@article{Jia2013,
  author  = {Jia, W. and Fu, J. and Cao, Z. and Wang, L. and Chi, X. and Gao, W. and Wang, L.-W.},
  title   = {Fast plane wave density functional theory molecular dynamics calculations on multi-{GPU} machines},
  journal = {J. Comput. Phys.},
  volume  = {251},
  pages   = {102--115},
  year    = {2013}
}

@article{Hamann2013,
  author  = {Hamann, D. R.},
  title   = {Optimized norm-conserving {V}anderbilt pseudopotentials},
  journal = {Phys. Rev. B},
  volume  = {88},
  pages   = {085117},
  year    = {2013}
}

@article{Lin1999,
  author  = {Lin, J. and Lee, M.-H. and Liu, Z.-P. and Chen, C. and Pickard, C. J.},
  title   = {Mechanism for linear and nonlinear optical effects in $\beta$-{BaB$_2$O$_4$} crystals},
  journal = {Phys. Rev. B},
  volume  = {60},
  pages   = {13380--13389},
  year    = {1999}
}

@article{Zhang2015,
  author  = {Zhang, B. B. and Lee, M.-H. and Yang, Z. H. and Jing, Q. and Pan, S. L. and Zhang, M. and Wu, H. P. and Su, X. and Li, C. S.},
  title   = {Simulated pressure-induced blue-shift of phase-matching region and nonlinear optical mechanism for {K$_3$B$_6$O$_{10}$X} ({X} = {Cl}, {Br})},
  journal = {Appl. Phys. Lett.},
  volume  = {106},
  pages   = {031906},
  year    = {2015}
}

@article{Levine1989,
  author  = {Levine, Z. H. and Allan, D. C.},
  title   = {Linear optical response in silicon and germanium including self-energy effects},
  journal = {Phys. Rev. Lett.},
  volume  = {63},
  pages   = {1719--1722},
  year    = {1989}
}

@article{Nastos2005,
  author  = {Nastos, F. and Olejnik, B. and Schwarz, K. and Sipe, J. E.},
  title   = {Scissors implementation within length-gauge formulations of the frequency-dependent nonlinear optical response of semiconductors},
  journal = {Phys. Rev. B},
  volume  = {72},
  pages   = {045223},
  year    = {2005}
}

@article{Veithen2005,
  author  = {Veithen, M. and Gonze, X. and Ghosez, Ph.},
  title   = {Nonlinear optical susceptibilities, {R}aman efficiencies, and electro-optic tensors from first-principles density functional perturbation theory},
  journal = {Phys. Rev. B},
  volume  = {71},
  pages   = {125107},
  year    = {2005}
}

@article{Crevecoeur1964,
  author  = {Crevecoeur, C.},
  title   = {Some ternary thallium chalcogenides},
  journal = {Acta Crystallogr.},
  volume  = {17},
  pages   = {757},
  year    = {1964}
}

@article{Hulliger1961,
  author  = {Hulliger, F.},
  title   = {New semiconductor compounds of the sulvanite type},
  journal = {Helv. Phys. Acta},
  volume  = {34},
  pages   = {379--382},
  year    = {1961}
}

@article{Delgado2009,
  author  = {Delgado, G. E. and Mora, A. J. and Grima-Gallardo, P. and Dur\'{a}n, S. and Mu\~{n}oz, M. and Quintero, M.},
  title   = {Synthesis and characterization of the ternary chalcogenide compound {Cu$_3$NbTe$_4$}},
  journal = {Chalcogenide Lett.},
  volume  = {6},
  pages   = {335--338},
  year    = {2009}
}

@article{Bolotina2014,
  author  = {Bolotina, N. B. and Brazhkin, V. V. and Dyuzheva, T. I. and Katayama, Y. and Kulikova, L. F. and Lityagina, L. V. and Nikolaev, N. A.},
  title   = {High-pressure polymorphism of {As$_2$S$_3$} and new {AsS$_2$} modification with layered structure},
  journal = {JETP Lett.},
  volume  = {98},
  pages   = {539--543},
  year    = {2013},
  doi     = {10.1134/S0021364013220025}
}

@book{Nakamoto2009,
  author    = {Nakamoto, K.},
  title     = {Infrared and Raman Spectra of Inorganic and Coordination Compounds},
  edition   = {6th},
  publisher = {Wiley},
  address   = {Hoboken},
  year      = {2009}
}

@article{Badikov1980,
  author  = {Badikov, V. V. and Matveev, I. N. and Pshenichnikov, S. M. and Rychik, O. V. and Trotsenko, N. K. and Ustinov, N. D. and Shcherbakov, S. I.},
  title   = {Growth and nonlinear properties of {HgGa$_2$S$_4$}},
  journal = {Sov. J. Quantum Electron.},
  volume  = {10},
  number  = {10},
  pages   = {1300--1301},
  year    = {1980},
  doi     = {10.1070/QE1980v010n10ABEH010581}
}

\end{document}